\documentclass[11pt]{article}
\usepackage[T1]{fontenc}
\usepackage[utf8]{inputenc}
\usepackage{lmodern}
\usepackage[a4paper,margin=1in]{geometry}
\usepackage{amsmath,amssymb,amsthm}
\usepackage{graphicx}
\usepackage{array}
\usepackage{booktabs}
\usepackage{authblk}
\usepackage[skip=8pt]{caption}
\usepackage{microtype}
\usepackage{xcolor}
\usepackage[colorlinks=true,linkcolor=blue!50!black,citecolor=blue!50!black,urlcolor=blue!50!black]{hyperref}
\graphicspath{{figures/}}

\newtheorem{theorem}{Theorem}
\newtheorem{lemma}[theorem]{Lemma}
\newtheorem{corollary}[theorem]{Corollary}
\newtheorem{proposition}[theorem]{Proposition}
\theoremstyle{remark}

\newcommand{\ket}[1]{|#1\rangle}
\newcommand{\bra}[1]{\langle #1|}
\newcommand{\braket}[2]{\langle #1|#2\rangle}
\newcommand{\Tr}{\operatorname{Tr}}
\newcommand{\dist}{\operatorname{dist}}
\newcommand{\cut}{\operatorname{cut}}
\newcommand{\pw}{\operatorname{pw}}
\newcommand{\EE}{\mathbb{E}}
\newcommand{\ZZ}{\mathbb{Z}}
\newcommand{\CC}{\mathbb{C}}
\newcommand{\norm}[1]{\|#1\|}
\newcommand{\abs}[1]{|#1|}
\newcommand{\fM}{f^{\mathrm{M}}}
\newcommand{\fD}{f^{\mathrm{D}}}
\newcommand{\off}{\operatorname{off}}

\title{Early measurement and truncation of QAOA light cones:\\ exact rules and worst-case error bounds}
\author[1,2]{Quoc Chuong Nguyen\thanks{Corresponding author. E-mail: \href{mailto:nguyenquocchuong2@duytan.edu.vn}{nguyenquocchuong2@duytan.edu.vn}}}
\affil[1]{Institute of Fundamental and Applied Sciences, Duy Tan University, Ho Chi Minh City 700000, Vietnam}
\affil[2]{Faculty of Natural Sciences, Duy Tan University, Da Nang 550000, Vietnam}

\date{December 16, 2026}

\hypersetup{
  pdftitle={Early measurement and truncation of QAOA light cones: exact rules and worst-case error bounds},
  pdfauthor={Quoc Chuong Nguyen}
}

\begin{document}
\maketitle

\begin{abstract}
In the quantum approximate optimization algorithm (QAOA) for Max-Cut, the probability that an edge is cut depends only on its light cone, the nodes within distance $p$, where $p$ is the depth. We study the error made when nodes of the light cone are replaced by classical bits too early. Our main results are worst-case error bounds with explicit constants for two such rules, for nodes at any distance and for weighted graphs. The first rule replaces a node by a classical Markov chain and is a form of Pauli-path truncation; the second deletes the later links of the node. The bounds show a simple mechanism: at fixed angles, every neighbour in the outer shell that has no other link into the light cone records the bit of the node and multiplies the Markov error by $|\cos\gamma_1|$, where $\gamma_1$ is the first cost angle. Explicit examples on three and four nodes attain both bounds at $p=2$. The exact rule behind the truncation is known: a node at distance $r$ can be measured right after mixer layer $p-r$. At $p=2$ the register then depends on how the neighbours of the edge are linked to each other, not on their degrees, and our schedule needs at most 7 qubits per edge on four of five test graphs and 21 on the fifth. At $p=3$ it needs far more on a graph with hubs. The bounds are often loose, rarely certify a useful truncation, and should not be used to choose between the two rules. All theorems, propositions and corollaries are formally verified in the proof assistant Lean.
\end{abstract}


\section{Introduction}

The quantum approximate optimization algorithm (QAOA)~\cite{farhi2014} prepares a state with $p$ layers of cost and mixer gates and measures the cost. For Max-Cut the expected cut is a sum over edges, and the term of an edge $(u,v)$ depends only on the nodes within distance $p$ of it~\cite{farhi2014}. If the degrees are bounded, this \emph{light cone} does not grow with the size of the graph, and it is widely used to evaluate or train QAOA with small circuits or on classical computers~\cite{streif2019,sack2024,hsu2026}.

\begin{figure}[t]
\centering
\includegraphics[width=0.95\textwidth]{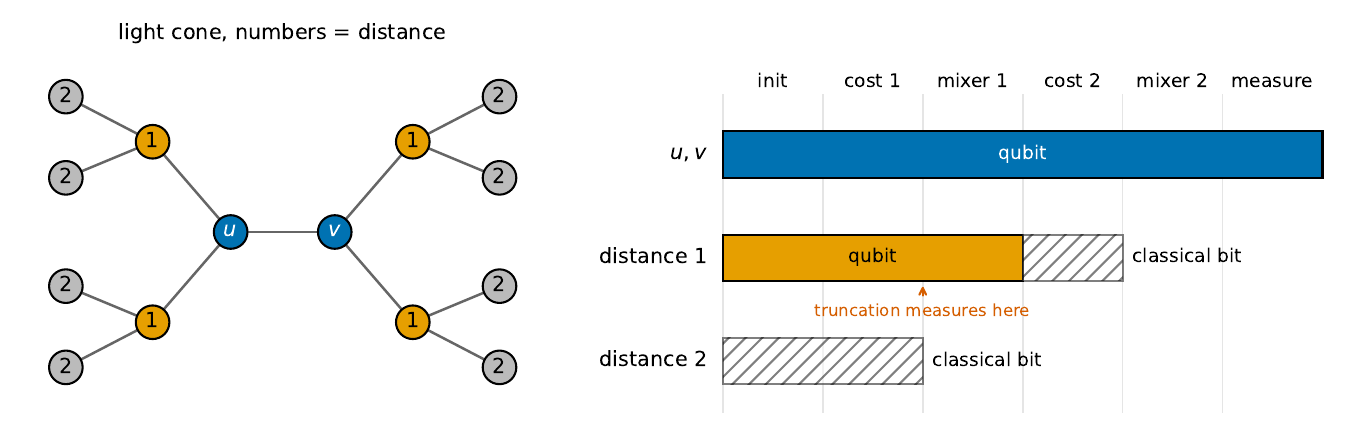}
\caption{The light cone of an edge $(u,v)$ at $p=2$. Left: distances from the edge. Right: how long each node must be a qubit (Theorem~\ref{thm:early}). Nodes at distance 2 are random bits from the start. Nodes at distance 1 can be measured after the first mixer, and their qubits can be reused. Truncation measures them before the first mixer, which causes an error.}
\label{fig:cone}
\end{figure}

The light cone can still contain many nodes, and one may want to treat some of them as classical bits. This paper asks two questions.
\begin{enumerate}
\item \emph{Which nodes can be made classical without any error, and when?} (Section~\ref{sec:exact} and Figure~\ref{fig:cone})
\item \emph{If a node is made classical too early, how large can the error be?} (Sections~\ref{sec:split}--\ref{sec:general})
\end{enumerate}
The answer to the first question is mostly known. The second is the subject of this paper. We study what truncation can cost in the worst case; we do not propose a ready-to-use method for saving qubits.

\paragraph{Contributions.}
\begin{itemize}
\item Error bounds in closed form for two truncation rules, in terms of the degrees, the angles and the outer neighbours of a node, at distance $p-1$ (Theorem~\ref{thm:bounds}) and at any distance and with link weights (Theorems~\ref{thm:chain} and~\ref{thm:delete}). They need no simulation.
\item A mechanism that makes a node safer to truncate: at fixed angles, each private outer neighbour multiplies the Markov error by $|\cos\gamma_1|$, because it records the bit of the node and so destroys the interference that the rule ignores.
\item Small examples that attain the bounds for one node at $p=2$, one of them also in the limit of small angles (Proposition~\ref{prop:sharp}).
\item A formal verification of all theorems, propositions and corollaries of this paper in the proof assistant Lean~4 (Section~\ref{sec:lean}).
\end{itemize}

\paragraph{When is there anything left to truncate?}
High degree alone is not a reason to truncate at $p=2$. A neighbour with a hundred links brings a hundred nodes into the light cone, but these are random bits from the start (Corollary~\ref{cor:shell}), and the neighbour itself needs a qubit only for a short time. What remains is the \emph{pathwidth} of the graph formed by the neighbours of the edge (Proposition~\ref{prop:register}), a number that is small for tree-like graphs and equals $m-1$ for $m$ nodes that are all linked to each other. Table~\ref{tab:register} shows that the registers are small on sparse graphs, hubs included. They are large when the neighbours are densely linked, as in networks with cliques. At $p=3$ the nodes close to the edge stay quantum for longer, and high degree matters again: on a Barab\'asi--Albert graph with 1000 nodes our schedule needs more than 30 qubits for half of the edges (Table~\ref{tab:p3}). This is where truncation is a real question. Our bounds answer it only for few edges (Section~\ref{sec:numerics}).

At $p=1$ the edge values have a closed form for every graph~\cite{wang2018}. Beyond that the exact value is hard in the worst case: for every fixed $p\ge2$, the expected cut is NP-hard to compute within an additive error $2^{-O(n)}$~\cite{wangjh2025} and \#P-hard to compute exactly or to exponential precision, even for a single pair of nodes~\cite{hadfield2026}. These results do not cover the constant errors considered here. If the light cones have small treewidth, an exact classical algorithm exists~\cite{wangjh2025}.

\paragraph{Relation to earlier work.}
\emph{Exact rules.} Section~\ref{sec:exact} applies known ideas. Measuring a qubit early and replacing the controlled phases that follow by classically controlled ones goes back to the semiclassical Fourier transform~\cite{griffiths1996}, and moving measurements in front of diagonal gates is a rule in recent qubit-reuse compilers~\cite{rovara2025}. Qubit reuse is known for QAOA~\cite{decross2023,hua2022,fang2023}, and DeCross et al.\ suggest applying it to the causal cone of few-body observables~\cite{decross2023}. That the light cone shrinks layer by layer is stated in~\cite{stollenwerk2022} and used in~\cite{song2026}; edge subgraphs are standard in the analysis of QAOA~\cite{wurtz2021}. Savings from diagonal gates in tensor networks are studied in~\cite{lykov2021}. Elman, Gavriel and Mann~\cite{elman2025} show that a graph state can be measured with $\pw+1$ simultaneously active qubits; Proposition~\ref{prop:register} is the corresponding count for our circuit.

\emph{Truncation rules.} The Markov rule of Section~\ref{sec:split} deletes, in the Heisenberg picture, exactly the Pauli strings that carry $X$ or $Y$ on the truncated node at the chosen time (Lemma~\ref{lem:markov}). Discarding Pauli strings with many $X$ and $Y$ factors was proposed for sparse Pauli dynamics~\cite{begusic2025}, and truncation is the basis of Pauli propagation~\cite{rudolph2026}. The rule itself is therefore not new. Theorem~\ref{thm:split} is a path sum in which only the truncated nodes are expanded; full path sums~\cite{wangjh2025} and quasi-probability cutting~\cite{mitarai2021} are standard, and cutting QAOA circuits at separating nodes is studied in~\cite{wagner2025}.

\emph{Error bounds.} The closest work we know is the ``shaded light cone'' of Eddins, Tran and Rall~\cite{eddins2024}. They bound the bias that an error at one place of a circuit causes in an observable by norms of commutators, and they add these bounds over the errors. A $Z$ measurement with averaged outcome is a $Z$ error with probability $\frac12$, so our Markov rule fits their setting, and our proofs use estimates of the same kind. There are two differences. They compute the norms numerically, for error mitigation; we bound them by formulas in the degrees and angles of QAOA. And we also use the state: the factor $|\cos\gamma_1|^{\ell}$ of the private neighbours comes from the state and is invisible to a norm of the observable. Table~\ref{tab:tree} shows how much this gains. For Pauli propagation, the discarded coefficients give a worst-case bound by the triangle inequality, but they have to be computed first~\cite{rudolph2026}; Angrisani et al.\ prove that truncation works on average over random circuits~\cite{angrisani2025}, which says nothing about a given graph at given angles. Borregaard, Christandl and Stilck Fran\c{c}a bound the error of evaluating a local observable on a smaller circuit inside its causal cone, for circuits that mix well~\cite{borregaard2021}. Wang, Su and Li bound the error of removing all gates more than $k$ steps from the edge by $O(\sin^{2k+1}\norm{\theta}_\infty)$, without tracking the degree~\cite{wang2026}. Their aim is a new light-cone ansatz; ours is to evaluate standard QAOA. Hadfield, Hogg and Rieffel treat a classical algorithm that imitates QAOA at $p=1$ for angles that shrink with the problem size~\cite{hadfield2022}. FrozenQubits fixes the values of high-degree nodes and solves the subproblems separately~\cite{ayanzadeh2023}, which changes the algorithm. Table~\ref{tab:related} compares the guarantees. To our knowledge, closed-form worst-case bounds for QAOA light-cone nodes in terms of degrees and angles (Theorems~\ref{thm:bounds}, \ref{thm:chain} and~\ref{thm:delete}), and examples that attain them (Proposition~\ref{prop:sharp}), are new.

\begin{table}[t]
\centering
\caption{Error guarantees for evaluating a local observable on a reduced circuit. The entries describe what the cited papers state, not what their methods could give.}
\label{tab:related}
\small
\begin{tabular}{@{}p{0.21\textwidth}p{0.25\textwidth}p{0.25\textwidth}p{0.19\textwidth}@{}}
\toprule
work & what is reduced & type of bound & degree dependence \\
\midrule
shaded light cones~\cite{eddins2024} & error channels that need mitigation & worst case, commutator norms computed numerically & through the numerics \\
Pauli propagation~\cite{rudolph2026,angrisani2025} & Pauli strings with small weight in the result & worst case from computed coefficients; or average over circuits & through the numerics; or none \\
small causal cones~\cite{borregaard2021} & early layers of the circuit & for circuits that mix well & none for graphs \\
light-cone ansatz~\cite{wang2026} & gates more than $k$ steps away, other ansatz & order of magnitude in the angles & not tracked \\
this paper & nodes of the QAOA light cone & worst case, closed formula, attained for one node at $p=2$ & explicit, with weights \\
\bottomrule
\end{tabular}
\end{table}

\section{Setting}\label{sec:setting}

Let $G=(V,E)$ be a finite simple graph and let $\cut(x)=\sum_{(a,b)\in E}[x_a\ne x_b]$ for $x\in\{0,1\}^V$. The QAOA state of depth $p$ is
\begin{equation}\label{eq:state}
\ket\psi=M_pD_p\cdots M_1D_1\ket{+}^{\otimes V},\qquad
D_k=e^{i\gamma_k\cut},\qquad
M_k=\prod_{w\in V}e^{-i\beta_kX_w},
\end{equation}
with real angles $\gamma_k,\beta_k$. This is the usual circuit for the cost operator $C=-\cut$. Fix an edge $(u,v)\in E$, let $P=[x_u\ne x_v]$ be the diagonal projector on its cut states, and put
\[
f=\bra\psi P\ket\psi ,
\]
the probability that the edge is cut. The expected cut is the sum of $f$ over all edges.

Let $L_r$ be the set of nodes at distance at most $r$ from $\{u,v\}$, so $L_0=\{u,v\}$. We write $N(w)$ for the neighbours of $w$, $d_w=|N(w)|$ for its degree, and $G[A]$ for the subgraph induced by $A\subseteq V$. For a node $w$ and an operator $\rho$, the dephasing map
\[
\Delta_w(\rho)=\sum_{x\in\{0,1\}}\ket x\!\bra x_w\,\rho\,\ket x\!\bra x_w
\]
describes a $Z$ measurement of $w$ whose outcome is averaged over.

We follow the observable backwards through the circuit. Put $A_p=P$ and, for $k=p,\dots,1$,
\begin{equation}\label{eq:heis}
B_k=M_k^\dagger A_kM_k,\qquad A_{k-1}=D_k^\dagger B_kD_k .
\end{equation}
Then $A_k$ is the observable seen by the state right after mixer $k$ (for $k=0$, by the initial state), and $f=\bra{+}A_0\ket{+}$.

\begin{lemma}[support]\label{lem:support}
$B_k$ and $A_k$ act as the identity outside $L_{p-k}$. In \eqref{eq:heis}, $M_k$ may be replaced by the mixers on $L_{p-k}$ alone, and $D_k$ by the phases of the links with at least one end in $L_{p-k}$ alone.
\end{lemma}
\begin{proof}
We use induction from $k=p$ downwards. $A_p=P$ acts on $L_0$. Suppose $A_k$ acts on $L_{p-k}$. Mixers on other nodes commute with $A_k$ and cancel, so $B_k$ acts on $L_{p-k}$. All link phases commute with each other, and a link phase with both ends outside $L_{p-k}$ commutes with $B_k$, so it cancels too. Every remaining link has both ends in $L_{p-k+1}$. Hence $A_{k-1}$ acts on $L_{p-k+1}$.
\end{proof}

We call the circuit with only these gates the \emph{reduced circuit}: cost layer $k$ contains the links that touch $L_{p-k}$, and mixer layer $k$ acts on $L_{p-k}$. It has the same observables $A_k,B_k$ as the full circuit. Lemma~\ref{lem:support} is exact: outside the light cone the observable is the identity, not only close to it as in Lieb--Robinson bounds. It uses that all cost gates are diagonal two-node phases.

\section{What can be made classical for free}\label{sec:exact}

\begin{lemma}[deferred measurement]\label{lem:deferred}
If $A$ commutes with $Z_w$, then $\Tr[A\rho]=\Tr[A\,\Delta_w(\rho)]$ for every $\rho$.
\end{lemma}
\begin{proof}
$\Tr[A\,\Delta_w(\rho)]=\Tr[\Delta_w(A)\,\rho]$ because the trace is cyclic, and $\Delta_w(A)=A$ because $A$ commutes with the projectors $\ket x\!\bra x_w$.
\end{proof}

\begin{theorem}[early measurement]\label{thm:early}
Let $p\ge1$. For every node $w$ at distance $r$ from the edge, $1\le r\le p$, insert a $Z$ measurement of $w$ right after mixer layer $p-r$ (for $r=p$, on the initial state). All these measurements together leave $f$ unchanged. After its measurement, $w$ enters the reduced circuit only through the phases $e^{i\gamma_{p-r+1}[x_a\ne x_w]}$ of cost layer $p-r+1$ on its neighbours $a\in L_{r-1}$, where $x_w$ is the measured bit.
\end{theorem}
\begin{proof}
Let $1\le r\le p$ and $k=p-r+1$. By Lemma~\ref{lem:support}, $B_k$ acts on $L_{p-k}=L_{r-1}$, which contains no node at distance $r$. Since $D_k$ is diagonal, $A_{k-1}=D_k^\dagger B_kD_k$ commutes with $Z_w$ for every $w$ at distance $r$. By Lemma~\ref{lem:deferred}, the measurements of these nodes right after mixer $k-1=p-r$ do not change the observable $A_{k-1}$. We go backwards through the circuit, for $r=1,2,\dots,p$. At each time the observable is the same as without measurements, so the recursion \eqref{eq:heis} continues unchanged. This is why all measurements can be inserted together: each one leaves the observable seen by the earlier ones as it was. The final value is $f$.

In the reduced circuit, $w$ is touched after mixer $p-r$ only by cost layers $k'\ge k$, through links that touch $L_{p-k'}$. For $k'=k$ these are the links to $L_{r-1}$. For $k'>k$ such a link has both ends in $L_{p-k'+1}\subseteq L_{r-1}$, so it does not contain $w$. No later mixer acts on $w$, since $w\notin L_{p-k'}$.
\end{proof}

For $r=p$ the measurement acts on $\ket+$ and returns a fair random bit. This gives the following statement, which we use for the outer shell.

\begin{corollary}[classical shell]\label{cor:shell}
Let $S=L_p\setminus L_{p-1}$. Then $f=2^{-|S|}\sum_{s\in\{0,1\}^S}f(s)$, where $f(s)$ is the cut probability of $(u,v)$ in the circuit on the qubits $L_{p-1}$ whose first cost layer uses the links of $G[L_{p-1}]$ and the links from $L_{p-1}$ to $S$ with $x_S=s$, and whose later cost layers use the links of $G[L_{p-1}]$.
\end{corollary}
\begin{proof}
Apply Theorem~\ref{thm:early} to the nodes of $S$. The reduced circuit only contains links of $G[L_{p-1}]$ and links from $L_{p-1}$ to $S$, the latter in the first layer only. Links of $G[L_{p-1}]$ that are missing in a later layer of the reduced circuit can be added back, since they cancel by Lemma~\ref{lem:support}.
\end{proof}

In an experiment one draws a fresh $s$ for each shot. The outcome is an unbiased sample, because $f$ is the average of $f(s)$. For $p=1$ the corollary leaves the two qubits $u,v$ for any degree.

\paragraph{Register size at $p=2$.}
Let $N_1=L_1\setminus L_0$ and let $S$ be the shell. By Theorem~\ref{thm:early}, each $w\in N_1$ can be measured after mixer~1 and its qubit reset. Choose one end of the edge, say $v$, to start late, and let $w_1,\dots,w_m$ be an order of $N_1$. The \emph{sequential schedule} for these choices draws the bits of $S$, gives a qubit to $u$, and then treats $w_1,\dots,w_m$ in turn. In step $j$ it
\begin{enumerate}
\item gives a qubit in state $\ket+$ to $w_j$ and to each neighbour of $w_j$ in $\{v,w_{j+1},\dots,w_m\}$ that does not have one yet;
\item applies all first-layer link phases of $w_j$ that have not been applied yet (phases with a shell node use its bit);
\item applies $e^{-i\beta_1X}$ to $w_j$, measures it, stores the outcome, and frees the qubit.
\end{enumerate}
Finally it gives a qubit to $v$ if $v$ has none, applies the first-layer phase of $(u,v)$, mixer~1 on $u,v$, the second cost layer with the stored outcomes, and mixer~2 on $u,v$, and measures $u,v$.

\begin{proposition}[register]\label{prop:register}
Let $p=2$ and $N_1\ne\emptyset$. The sequential schedule samples the cut of $(u,v)$ with probability exactly $f$, for every order of $N_1$. Let $b_j$ be the number of nodes $w_i$, $i>j$, with a neighbour among $w_1,\dots,w_j$, and let $e_j=1$ if $v$ has such a neighbour and $e_j=0$ otherwise. The schedule uses
\[
\max\big\{2,\ \max_j(2+b_j+e_j)\big\}
\]
qubits. For the best order this is at most $3+\pw(G[N_1])$, where $\pw$ denotes the pathwidth, and it is exactly $2+\pw(G[N_1])$ if $v$ has no neighbour in $N_1$.
\end{proposition}
\begin{proof}
When the mixer of $w_j$ is applied, all its first-layer phases have been applied. Phases applied later do not touch $w_j$ in the first layer, so they commute with its mixer and its measurement. The schedule is thus a reordering of commuting operations in the circuit of Theorem~\ref{thm:early}, and the outcome has probability $f$.

In step $j$ the occupied qubits are $u$, $w_j$, the $b_j$ nodes $w_i$ with $i>j$ that have a neighbour among $w_1,\dots,w_j$, and $v$ if $e_j=1$. At the end they are $u$ and $v$. This gives the formula. The minimum of $\max_jb_j$ over all orders is the vertex separation number of $G[N_1]$ (defined there with the reversed order, which gives the same minimum). It equals the pathwidth~\cite{kinnersley1992}. The last two claims follow from $e_j\le1$ and, if $v$ has no neighbour in $N_1$, from $e_j=0$ for all $j$. The same argument gives the number of active qubits of a graph state~\cite{elman2025}.
\end{proof}

If no two neighbours of the edge are linked to each other, three qubits are enough, whatever the degrees. If $N_1$ is a clique with $m$ nodes that are all linked to both ends, the schedule needs $m+2$ qubits and saves nothing beyond the shell. We only compare schedules of this kind; we do not claim that no other circuit does better.

Table~\ref{tab:register} gives the register sizes on five graphs. For each edge we took the better choice of the late end. The connected components of $G[N_1]$ are treated one after the other, first those without a neighbour of $v$. For components with at most 11 nodes we computed the best order exactly, by dynamic programming over subsets. For larger ones we used a greedy order that keeps the number of open qubits small. We compared the result with a lower bound: each component, together with $v$, needs at least the pathwidth of its graph, which is at least its treewidth, and for this we used the contraction degeneracy, the largest minimum degree seen while contracting edges. An edge counts as \emph{optimal} in the table if both numbers agree, so that no sequential schedule does better; for the other edges the number is only an upper bound. In the Barab\'asi--Albert graph with 1000 nodes some edges have more than a hundred neighbours, but at most 6 qubits are needed. Starting $v$ late saves a qubit on 25 to 55\% of the edges of the last four graphs, but it does not change their largest registers. Ten other random graphs per family give similar numbers: the largest register is 3 for the 3-regular graphs and 5 or 6 for the Barab\'asi--Albert graphs.

\begin{table}[t]
\centering
\caption{Qubits per edge at $p=2$: inner ball $L_1$ (classical shell only), sequential schedule with both ends of the edge present from the start ($3+\pw$), and sequential schedule with one late end. The last column gives the share of edges on which the last number is proved to be the smallest for a sequential schedule. The Barab\'asi--Albert graphs attach each new node with two links. Isolated nodes of the co-authorship network (128 of 1589) are left out.}
\label{tab:register}
\begin{tabular}{lrrrrrrr}
\toprule
 & \multicolumn{2}{c}{inner ball} & \multicolumn{2}{c}{both ends early} & \multicolumn{2}{c}{one late end} & \\
graph & mean & max & mean & max & mean & max & optimal \\
\midrule
random 3-regular, 1000 nodes & 6.0 & 6 & 3.0 & 4 & 3.0 & 3 & 100\% \\
Barab\'asi--Albert, 300 nodes & 16.1 & 67 & 3.7 & 5 & 3.1 & 5 & 94.5\% \\
Barab\'asi--Albert, 1000 nodes & 21.1 & 140 & 3.5 & 6 & 3.1 & 6 & 96.7\% \\
US power grid~\cite{watts1998}, 4941 nodes & 7.4 & 27 & 3.5 & 7 & 3.0 & 7 & 98.8\% \\
co-authorship network~\cite{newman2006}, 1461 nodes & 9.8 & 46 & 6.8 & 21 & 6.5 & 21 & 95.6\% \\
\bottomrule
\end{tabular}
\end{table}

\paragraph{The price of the small register.}
The neighbours are measured and reset one after another while $u$ stays coherent, so an edge with $|N_1|$ neighbours needs up to $|N_1|$ rounds of measurement and reset. The time for these rounds must stay well below the coherence time of $u$. This is a mild condition for 4 neighbours and a severe one for the 138 neighbours of the largest edge in Table~\ref{tab:register}. A readout error enters the second cost layer as a wrong phase. If each outcome is read wrongly with probability $q$, independently, then
\begin{equation}\label{eq:readout}
\abs{f_q-f}\le q\sum_{w\in N_1}\kappa_w ,
\end{equation}
with $\kappa_w\le1$ from Theorem~\ref{thm:bounds}, or from Corollary~\ref{cor:mixer} if $w$ has one link to the edge. Indeed, a wrong outcome replaces the observable $O_{x}$ of the proof of Theorem~\ref{thm:bounds} (step 2) by $O_{1-x}$, and $\norm{O_0-O_1}\le\kappa_w$ (step 5); the outcomes are treated one at a time. On the 3-regular tree at its optimal angles the right-hand side is $1.73\,q$, so a readout error of 1\% costs at most 0.017. For edges with many neighbours the bound grows with their number.

\paragraph{Register size at $p=3$.}
Nodes at distance 3 are now random bits, nodes at distance 2 can be measured after mixer~1, and nodes at distance 1 after mixer~2. A node at distance 1 needs its qubit until all its neighbours have passed mixer~1, because the second cost layer links it to all of them. We ordered the first mixers greedily, always taking the node that opens the fewest new qubits. Table~\ref{tab:p3} shows the result. If every node uses one qubit for one time interval, linked nodes within distance 2 must be open at the same time, so at least $1+\pw(G[L_2])$ qubits are needed. Our greedy numbers are far above our lower bound for this quantity on the graphs with hubs, so better schedules may exist. For the 3-regular graph and the power grid the registers are small, as at $p=2$. For the larger Barab\'asi--Albert graph the schedule needs more than 30 qubits on 52\% of the edges, and up to 134.

\begin{table}[t]
\centering
\caption{Qubits per edge at $p=3$ for 200 random edges per graph: nodes within distance 2 (classical shell only), greedy schedule, and lower bound from the contraction degeneracy of $G[L_2]$ for schedules in which every node uses one qubit for one time interval.}
\label{tab:p3}
\begin{tabular}{lrrrrrr}
\toprule
 & \multicolumn{2}{c}{within distance 2} & \multicolumn{2}{c}{greedy schedule} & \multicolumn{2}{c}{lower bound} \\
graph & mean & max & median & max & median & max \\
\midrule
random 3-regular, 1000 nodes & 14.0 & 14 & 6 & 7 & 2 & 3 \\
Barab\'asi--Albert, 300 nodes & 79.6 & 206 & 17 & 52 & 6 & 13 \\
Barab\'asi--Albert, 1000 nodes & 141.1 & 618 & 32 & 134 & 5 & 20 \\
US power grid & 19.2 & 76 & 7 & 20 & 3 & 7 \\
co-authorship network & 18.8 & 93 & 8 & 35 & 5 & 20 \\
\bottomrule
\end{tabular}
\end{table}

\section{Exact decomposition of truncated nodes}\label{sec:split}

From now on $p\ge2$. Let $R\subseteq L_{p-1}\setminus L_{p-2}$ be a set of nodes at distance $p-1$. By Theorem~\ref{thm:early} these nodes can be measured after mixer~1, but in general not before it. We call them \emph{truncated} when they are treated as classical bits already in the first cost layer. Let $K=L_{p-1}\setminus R$ be the kept qubits and $S=L_p\setminus L_{p-1}$ the shell. For $w\in R$ let
\[
c_w=|N(w)\cap L_{p-2}|\ge1
\]
be the number of links that lead from $w$ towards the edge. At $p=2$ this is the number of links to $\{u,v\}$, so $c_w\in\{1,2\}$.

For bits $s\in\{0,1\}^S$ and $y,x\in\{0,1\}^R$, let $\ket{\Phi_s(y,x)}$ be the state of the qubits $K$ produced from $\ket+^{\otimes K}$ by the following circuit. The first cost layer uses all links of $G[L_p]$, with $x_R=y$ and $x_S=s$. The second cost layer uses the links of $G[K]$ and those between $K$ and $R$, with $x_R=x$. Later cost layers use the links of $G[K]$. All mixers act on $K$. Links between two classical nodes contribute a phase to the first layer. This phase depends on $y$ and must be kept, once for every such link, because it does not cancel between different $y$ and $y'$. Finally put
\[
a_{xy}=\tfrac1{\sqrt2}\bra xe^{-i\beta_1X}\ket y=\tfrac1{\sqrt2}\begin{cases}\cos\beta_1,&x=y,\\-i\sin\beta_1,&x\ne y.\end{cases}
\]

\begin{theorem}[exact decomposition]\label{thm:split}
For every $p\ge2$, all real angles and every $R\subseteq L_{p-1}\setminus L_{p-2}$,
\begin{equation}\label{eq:split}
f=\frac1{2^{|S|}}\sum_{s}\sum_{x}\sum_{y,y'}\Big(\prod_{w\in R}a^*_{x_wy'_w}a_{x_wy_w}\Big)\bra{\Phi_s(y',x)}P\ket{\Phi_s(y,x)} ,
\end{equation}
where $s\in\{0,1\}^S$ and $x,y,y'\in\{0,1\}^R$.
\end{theorem}
\begin{proof}
By Corollary~\ref{cor:shell} we may fix $s$ with weight $2^{-|S|}$ and work on the qubits $L_{p-1}=K\cup R$. Write $\ket+^{\otimes R}=2^{-|R|/2}\sum_y\ket y_R$. The first cost layer is diagonal. On $\ket y_R$ it acts on $K$ with $x_R=y$, including the scalar phases of links inside $R\cup S$. The first mixer on $R$ maps $2^{-|R|/2}\ket y_R$ to $\sum_x\prod_wa_{x_wy_w}\ket x_R$.

In the reduced circuit, $R$ is touched after mixer~1 only by the links to $L_{p-2}$ in cost layer~2 (Theorem~\ref{thm:early} with $r=p-1$). These are diagonal, so on $\ket x_R$ they act on $K$ with $x_R=x$. The remaining links that $\Phi_s$ has in addition to the reduced circuit cancel by Lemma~\ref{lem:support}. The final state is therefore equivalent, for the observable $P$, to
\[
\sum_x\ket x_R\otimes\sum_y\Big(\prod_{w\in R}a_{x_wy_w}\Big)\ket{\Phi_s(y,x)} .
\]
$P$ acts as the identity on $R$, so terms with different $x$ do not interfere, while $y$ and $y'$ are summed independently. This is \eqref{eq:split}.
\end{proof}

\paragraph{Two classical rules.}
The terms with $y=y'$ have the weights $|a_{x_wy_w}|^2$, which equal $\frac12\cos^2\beta_1$ for $x_w=y_w$ and $\frac12\sin^2\beta_1$ otherwise. They form a probability distribution. This suggests two ways to treat $R$ classically.
\begin{itemize}
\item \textbf{Markov rule}, value $\fM$: keep only the terms $y=y'$ in \eqref{eq:split}. Each $w\in R$ is a fair random bit in the first cost layer, and this bit flips with probability $\sin^2\beta_1$ before the second.
\item \textbf{Deletion rule}, value $\fD$: each $w\in R$ is a fair random bit in the first cost layer, and its links are deleted from the second.
\end{itemize}
The terms with $y\ne y'$ are the interference between the two values of a truncated bit. The Markov rule sets exactly these terms to zero and changes nothing else. The absolute values of all weights in \eqref{eq:split}, including the factor $2^{-|S|}$, sum to $(1+|\sin2\beta_1|)^{|R|}$. For each node this exceeds 1 unless $\sin2\beta_1=0$.

\section{Error bounds}\label{sec:bounds}

\begin{lemma}\label{lem:markov}
$\fM$ is the value of the circuit \eqref{eq:state} in which every $w\in R$ is measured in the $Z$ basis between cost layer~1 and mixer~1. Equivalently, it is obtained by deleting from $B_1$ all Pauli strings that contain $X$ or $Y$ on a node of $R$.
\end{lemma}
\begin{proof}
In the proof of Theorem~\ref{thm:split}, this measurement removes the coherence between $\ket y_R$ and $\ket{y'}_R$ for $y\ne y'$ before the mixer acts. Only the terms with $y=y'$ remain. For the second statement, $\Tr[B_1\Delta_w(\rho)]=\Tr[\Delta_w(B_1)\rho]$, and $\Delta_w$ keeps the Pauli strings with $1$ or $Z$ on $w$ and maps those with $X$ or $Y$ on $w$ to zero.
\end{proof}

\begin{theorem}[truncation error]\label{thm:bounds}
Let $p\ge2$ and $R\subseteq L_{p-1}\setminus L_{p-2}$. For $w\in R$ let $\ell_w$ be the number of its \emph{private} shell neighbours, that is, of nodes $a\in S\cap N(w)$ with $N(a)\cap L_{p-1}=\{w\}$. Put
\[
\kappa_w=\sin\Big(\min\big\{\tfrac\pi2,\;c_w\dist(\gamma_2,\pi\ZZ)\big\}\Big)\le1 .
\]
For all real angles,
\begin{align}
\abs{\fM-f}&\le\sum_{w\in R}\frac{\abs{\sin2\beta_1}}2\;\kappa_w\,\abs{\cos\gamma_1}^{\ell_w}\sqrt{1-\cos^{2(d_w-\ell_w)}\gamma_1}\,,\label{eq:markov}\\
\abs{\fD-f}&\le\sum_{w\in R}\sin\Big(\min\big\{\tfrac\pi2,\;\tfrac{c_w}2\dist(\gamma_2,2\pi\ZZ)\big\}\Big)\le\sum_{w\in R}c_w\,\abs{\sin\tfrac{\gamma_2}2}\,.\label{eq:drop}
\end{align}
\end{theorem}

The Markov term \eqref{eq:markov} is a product of three quantities. The factor $\frac12|\sin2\beta_1|$ measures how strongly mixer~1 turns the coherence of $w$ into a classical bit. The factor $\kappa_w$ measures how strongly the result depends on this bit through the second cost layer. The remaining factors measure how much coherence $w$ has left after the first cost layer, given what its neighbours know about it. Since $|\cos\gamma_1|^{\ell}\sqrt{1-\cos^{2(d-\ell)}\gamma_1}\le\sqrt{1-\cos^{2d}\gamma_1}$, private neighbours only improve the bound. The proof uses the following estimate twice. Stampfli proved that the norm of the map $Q\mapsto Qg-gQ$ equals $2\inf_{\zeta}\norm{g-\zeta}$~\cite{stampfli1970}; we only need the easy inequality, so we include its proof.

\begin{lemma}\label{lem:arc}
Let $O$ be Hermitian with $0\le O\le1$, and let $g$ be a unitary whose eigenvalues all lie on an arc of the unit circle with half-angle $\alpha\ge0$. Then $\norm{g^\dagger Og-O}\le\sin(\min\{\frac\pi2,\alpha\})$.
\end{lemma}
\begin{proof}
Let $Q=O-\frac12$, so $\norm Q\le\frac12$. For every $\zeta\in\CC$,
\[
\norm{g^\dagger Og-O}=\norm{Qg-gQ}=\norm{Q(g-\zeta)-(g-\zeta)Q}\le2\norm Q\,\norm{g-\zeta}\le\norm{g-\zeta}.
\]
If $\alpha\ge\frac\pi2$, take $\zeta=0$. If $\alpha<\frac\pi2$, we may multiply $g$ by a phase so that the arc is centred at 1, and take $\zeta=\cos\alpha$. For an eigenvalue $e^{i\varphi}$ with $|\varphi|\le\alpha$ we get $|e^{i\varphi}-\cos\alpha|^2=1-2\cos\varphi\cos\alpha+\cos^2\alpha\le1-\cos^2\alpha=\sin^2\alpha$.
\end{proof}

\begin{proof}[Proof of \eqref{eq:markov}]
\emph{Step 1: one node at a time.} Let $\rho_0=D_1\ket+\!\bra+D_1^\dagger$, with every node a qubit. Number $R=\{w_1,\dots,w_m\}$ and put $\rho_j=\Delta_{w_j}(\rho_{j-1})$ and $f_j=\Tr[M_1^\dagger A_1M_1\,\rho_j]$. Then $f_0=f$, and $f_m=\fM$ by Lemma~\ref{lem:markov}. It is enough to bound $|f_{j-1}-f_j|$ by the term of $w=w_j$ in \eqref{eq:markov}.

\emph{Step 2: isolate the coherence of $w$.} By Lemma~\ref{lem:support}, $B_2$ acts on $L_{p-2}$, so $A_1=D_2^\dagger B_2D_2$ is diagonal in $x_w$:
\[
A_1=\sum_{x\in\{0,1\}}\ket x\!\bra x_w\otimes O_x,\qquad 0\le O_x\le1 .
\]
Let $M_1'$ be the first mixer on all nodes except $w$. Since
\[
e^{i\beta X}\ket x\!\bra xe^{-i\beta X}=\tfrac12\big(1+(-1)^x(\cos2\beta\,Z+\sin2\beta\,Y)\big),
\]
the part of $M_1^\dagger A_1M_1$ that is not diagonal in $x_w$ is
\[
\tfrac12\sin2\beta_1\;Y_w\otimes B,\qquad B=M_1'^\dagger(O_0-O_1)M_1' .
\]
The operator $\rho_{j-1}-\Delta_w(\rho_{j-1})$ has only off-diagonal blocks in $x_w$, and $\Tr[(Y_w\otimes B)\Delta_w(\rho_{j-1})]=0$. Hence
\begin{equation}\label{eq:step2}
f_{j-1}-f_j=\tfrac12\sin2\beta_1\,\Tr\big[(Y_w\otimes B)\,\rho_{j-1}\big].
\end{equation}

\emph{Step 3: overlap.} The maps $\Delta_{w_i}$ commute with conjugation by the diagonal unitary $D_1$. So $\rho_{j-1}$ is the uniform mixture, over the bits $t$ of $w_1,\dots,w_{j-1}$, of the pure states obtained by applying $D_1$ to $\ket t$ on these nodes and $\ket+$ on all others. Each such state has the form $\frac1{\sqrt2}(\ket0_w\ket{\Phi_0^t}+\ket1_w\ket{\Phi_1^t})$ with unit vectors $\Phi^t_0,\Phi^t_1$. Therefore
\begin{gather*}
\Tr\big[(Y_w\otimes B)\rho_{j-1}\big]=\EE_t\operatorname{Im}\bra{\Phi_0^t}B\ket{\Phi_1^t}=\EE_t\Tr[BH_t],\\
H_t=\tfrac1{2i}\big(\ket{\Phi_1^t}\!\bra{\Phi_0^t}-\ket{\Phi_0^t}\!\bra{\Phi_1^t}\big).
\end{gather*}
Let $z_t=\braket{\Phi_0^t}{\Phi_1^t}$. The Hermitian operator $H_t$ has rank at most 2, trace $\operatorname{Im}z_t$, and $\Tr H_t^2=\frac12\big(1-\operatorname{Re}(z_t^2)\big)$. Its two eigenvalues therefore have the product $-\frac14(1-|z_t|^2)\le0$ and the difference $\sqrt{(\operatorname{Im}z_t)^2+1-|z_t|^2}=\sqrt{1-(\operatorname{Re}z_t)^2}$. As they do not have the same sign, this difference is the trace norm of $H_t$, and
\[
\big|\operatorname{Im}\bra{\Phi_0^t}B\ket{\Phi_1^t}\big|\le\norm B\sqrt{1-(\operatorname{Re}z_t)^2}.
\]

\emph{Step 4: private neighbours and average overlap.} We use the reduced circuit, in which a private neighbour $a$ of $w$ has only one link, the one to $w$ in cost layer~1. The state $\Phi_x^t$ then has the product form $\widetilde\Phi_x^t\otimes\bigotimes_a\phi_x$ with $\phi_x=\frac1{\sqrt2}\sum_{y}e^{i\gamma_1[y\ne x]}\ket y$, where $a$ runs over the $\ell_w$ private neighbours. By Lemma~\ref{lem:support}, $A_1$ acts as the identity on the shell, and so does $B$. As $\braket{\phi_0}{\phi_1}=\cos\gamma_1$, we get
\[
\bra{\Phi_0^t}B\ket{\Phi_1^t}=\cos^{\ell_w}\!\gamma_1\,\bra{\widetilde\Phi_0^t}B\ket{\widetilde\Phi_1^t}.
\]
We apply step~3 to $\widetilde\Phi_0^t,\widetilde\Phi_1^t$ with overlap $\widetilde z_t$. The vector $\widetilde\Phi_1^t$ is obtained from $\widetilde\Phi_0^t$ by the phase $e^{i\gamma_1\Sigma}$ with $\Sigma=\sum_{a}\big([x_a\ne1]-[x_a\ne0]\big)$, a sum of $d_w-\ell_w$ terms $\pm1$ over the other neighbours $a$ of $w$. The bits of all nodes other than $w$, those in $t$ included, are independent and uniform in the first cost layer. This is a statement about the outcome probabilities in the computational basis, which diagonal phases do not change; the state itself is entangled. Hence $\EE_t\widetilde z_t=\cos^{d_w-\ell_w}\gamma_1$, which is real. The function $q\mapsto\sqrt{1-q^2}$ is concave on $[-1,1]$, so Jensen's inequality gives
\[
\EE_t\sqrt{1-(\operatorname{Re}\widetilde z_t)^2}\le\sqrt{1-\cos^{2(d_w-\ell_w)}\gamma_1}\,.
\]

\emph{Step 5: norm of $B$.} We have $\norm B=\norm{O_0-O_1}$. In the reduced circuit, the second-layer links of $w$ are its $c_w$ links to $L_{p-2}$. Changing $x_w$ from 0 to 1 multiplies $D_2$ by
\[
g=\prod_{a\in N(w)\cap L_{p-2}}e^{i\gamma_2([x_a\ne1]-[x_a\ne0])}=\prod_{a\in N(w)\cap L_{p-2}}e^{i\gamma_2Z_a},
\]
so $O_1=g^\dagger O_0g$. Replacing $\gamma_2$ by $\gamma_2+\pi$ changes $g$ only by a sign, so we may assume $|\gamma_2|=\dist(\gamma_2,\pi\ZZ)$. The eigenvalues of $g$ then lie on an arc of half-angle $c_w\dist(\gamma_2,\pi\ZZ)$, and Lemma~\ref{lem:arc} gives $\norm B\le\kappa_w$.

Inserting steps 3--5 in \eqref{eq:step2} bounds $|f_{j-1}-f_j|$ by the term of $w_j$, and the triangle inequality gives \eqref{eq:markov}.
\end{proof}

\begin{proof}[Proof of \eqref{eq:drop}]
Start from the exact reduced circuit, with every $w\in R$ a qubit, and delete the second-layer links of the nodes of $R$, one node at a time. For $w\in R$ these links form the diagonal gate $g_w=\prod_{a\in N(w)\cap L_{p-2}}e^{i\gamma_2[x_a\ne x_w]}$. Cost gates commute, so removing $g_w$ changes the value by at most $\norm{g_w^\dagger B_2g_w-B_2}$, where $0\le B_2\le1$; the other second-layer gates only conjugate this difference by a unitary. The eigenvalues of $g_w$ are $e^{i\gamma_2j}$ with $0\le j\le c_w$. We may assume $|\gamma_2|=\dist(\gamma_2,2\pi\ZZ)$, so they lie on an arc of half-angle $\frac{c_w}2\dist(\gamma_2,2\pi\ZZ)$. Lemma~\ref{lem:arc} gives the first bound for each node.

After all deletions, no gate other than mixers acts on $R$ after the first cost layer. The observable right after cost layer~1 is then the identity on $R$. By Lemma~\ref{lem:deferred} the nodes of $R$ can be measured before that diagonal layer, where they are fair random bits. This is exactly the deletion rule, so no further error occurs.

For the second inequality, let $\varphi=\frac12\dist(\gamma_2,2\pi\ZZ)\in[0,\frac\pi2]$, so $\sin\varphi=|\sin\frac{\gamma_2}2|$, and let $c=c_w$. If $c\varphi\le\frac\pi2$, then $\sin c\varphi\le c\sin\varphi$ by induction on $c$. If $c\varphi>\frac\pi2$, then $c\sin\varphi\ge\frac{2c\varphi}\pi>1$ by concavity of the sine on $[0,\frac\pi2]$.
\end{proof}

\paragraph{Reading the bounds.}
A truncated node is harmless for the Markov rule if the first mixer does not turn classical bits into superpositions ($\sin2\beta_1=0$), if the first cost layer does not entangle it ($\gamma_1\in\pi\ZZ$), or if its second-layer phases cannot change the result ($\gamma_2\in\pi\ZZ$). It is also nearly harmless, at fixed angles with $|\cos\gamma_1|<1$, if it has many private shell neighbours: each of them records the bit of $w$ in the first cost layer, and this destroys the interference that the rule ignores.

\begin{corollary}\label{cor:small}
For each $w\in R$, the Markov term in \eqref{eq:markov} is at most the first deletion term in \eqref{eq:drop}. Moreover,
\[
\abs{\fM-f}\le\tfrac12\abs{\sin2\beta_1\,\sin\gamma_1\,\sin\gamma_2}\sum_{w\in R}c_w\sqrt{d_w-\ell_w}\,.
\]
\end{corollary}
\begin{proof}
Let $\varphi=\frac{c_w}2\dist(\gamma_2,2\pi\ZZ)$. Since $\dist(\gamma_2,\pi\ZZ)\le\dist(\gamma_2,2\pi\ZZ)$, the Markov term is at most $\frac12\sin(\min\{\frac\pi2,2\varphi\})$. If $2\varphi\le\frac\pi2$, this is $\sin\varphi\cos\varphi\le\sin\varphi$. Otherwise it is $\frac12<\sin\frac\pi4\le\sin(\min\{\frac\pi2,\varphi\})$. For the second claim, we drop the factor $|\cos\gamma_1|^{\ell_w}\le1$; $\kappa_w\le c_w|\sin\gamma_2|$ follows as in the proof of \eqref{eq:drop}, and Bernoulli's inequality gives $\cos^{2d}\gamma_1=(1-\sin^2\gamma_1)^d\ge1-d\sin^2\gamma_1$.
\end{proof}

For small angles, the Markov \emph{bound} is thus of third order in the angles and the deletion bound of first order. The actual errors are of higher order. On random small graphs at $p=2$ and 3, with one truncated node and all angles scaled together, the deletion error scaled with power 4 in all 120 cases. The Markov error scaled with power 6 in 103 of 104 cases with one link to the edge, and with power 4 in all 16 cases with two links. It was the smaller error in every case. This does not rank the rules at larger angles: at the optimal angles of regular trees the deletion rule has the smaller error (Table~\ref{tab:tree}).

At $p=2$ the bounds above ignore the last mixer. For a node with a single link to the edge it can be included exactly, because then only one end of the edge feels the bit of the node.

\begin{corollary}[last mixer]\label{cor:mixer}
Let $p=2$. For every $w\in R$ with $c_w=1$, the factor $\kappa_w$ in \eqref{eq:markov} can be replaced by $|\sin2\beta_2\,\sin\gamma_2|$, and the term of $w$ in the first sum of \eqref{eq:drop} by $|\sin2\beta_2\,\sin\frac{\gamma_2}2|$.
\end{corollary}
\begin{proof}
Let $u$ be the neighbour of $w$ in the edge. We have $P=\frac12(1-Z_uZ_v)$ and $M_2^\dagger Z_aM_2=\cos2\beta_2\,Z_a+\sin2\beta_2\,Y_a$ for $a\in\{u,v\}$, so
\[
B_2=\tfrac12-\tfrac12\big(\cos2\beta_2\,Z_u+\sin2\beta_2\,Y_u\big)\otimes Q_v,\qquad \norm{Q_v}=1 .
\]
In step~5 of the proof of \eqref{eq:markov} we have $g=e^{i\gamma_2Z_u}$, which commutes with the $Z_u$ part. Conjugation by $g$ rotates $Y_u$ by the angle $2\gamma_2$ in the $XY$ plane, so $\norm{g^\dagger Y_ug-Y_u}=2|\sin\gamma_2|$ and $\norm B=\norm{g^\dagger B_2g-B_2}\le\frac12|\sin2\beta_2|\cdot2|\sin\gamma_2|$. In the proof of \eqref{eq:drop}, $g_w$ equals $e^{-i\gamma_2Z_uZ_w/2}$ up to a phase. For each value of $Z_w$ it rotates $Y_u$ by the angle $\pm\gamma_2$, which gives $\norm{g_w^\dagger B_2g_w-B_2}\le\frac12|\sin2\beta_2|\cdot2|\sin\frac{\gamma_2}2|$.
\end{proof}

\paragraph{How the sum grows with the degree.}
Consider the infinite $D$-regular tree at $p=2$, where the value $f$ can be computed exactly for every $D$~\cite{basso2022}, and truncate all $2(D-1)$ neighbours of the edge. Each has $c_w=1$, degree $D$ and $\ell_w=D-1$ private neighbours. Good cost angles scale as $\gamma_k=g_k/\sqrt D$~\cite{basso2022}. For fixed $g_1,g_2,\beta_1,\beta_2$, Theorem~\ref{thm:bounds} with Corollary~\ref{cor:mixer} then gives
\begin{align*}
\abs{\fM-f}&\le(D-1)\,\abs{\sin2\beta_1\sin2\beta_2\sin\gamma_2\sin\gamma_1}\,\abs{\cos\gamma_1}^{D-1}\\
&\longrightarrow\;\abs{\sin2\beta_1\sin2\beta_2\,g_1g_2}\,e^{-g_1^2/2}\qquad(D\to\infty),
\end{align*}
which stays bounded. Without the factor for private neighbours it would grow like $\sqrt D$, and the deletion bound does grow like $\sqrt D$. So does the bound that only uses the norm of the observable, $\frac12|\sin2\beta_1|\,\kappa_w$ per node (column ``norm only'' in Table~\ref{tab:tree}): at $D=1000$ it is 18, against 0.33 with the state taken into account. Note also what does \emph{not} happen: because the good angles shrink with the degree, $|\cos\gamma_1|^{D-1}$ tends to the constant $e^{-g_1^2/2}$, and the sum of the bounds does not go to zero. The bounded Markov bound is an improvement in scaling only: the true error still decreases with $D$, roughly like $1/\sqrt D$ in the table, and the bound does not. On these trees nothing is gained by truncation, since the exact schedule needs three qubits.

\paragraph{The bounds do not rank the rules.}
In every row of Table~\ref{tab:tree} the Markov bound is smaller than the deletion bound, but the deletion rule has the smaller error; at $D=3$ it is 0.014 against 0.108. The comparison of bounds in Corollary~\ref{cor:small} must therefore not be read as a comparison of errors, and the bounds should not be used to choose a rule.

\begin{table}[t]
\centering
\caption{Infinite $D$-regular tree, $p=2$, optimal angles, all $2(D-1)$ neighbours of the edge truncated. The bounds are the sums of Theorem~\ref{thm:bounds} with Corollary~\ref{cor:mixer}. The column ``norm only'' omits the factors of \eqref{eq:markov} that come from the state, $|\cos\gamma_1|^{\ell_w}\sqrt{1-\cos^{2(d_w-\ell_w)}\gamma_1}$. The column ``without $\ell_w$'' sets $\ell_w=0$ and omits Corollary~\ref{cor:mixer}. Bounds above 1 say nothing.}
\label{tab:tree}
\begin{tabular}{rrrrrrrr}
\toprule
 & & \multicolumn{4}{c}{Markov rule} & \multicolumn{2}{c}{deletion rule} \\
$D$ & $f$ & error & bound & norm only & without $\ell_w$ & error & bound \\
\midrule
3 & 0.7559 & 0.1082 & 0.28 & 0.77 & 1.01 & 0.0143 & 0.96 \\
10 & 0.6317 & 0.0455 & 0.31 & 1.68 & 2.19 & 0.0113 & 2.02 \\
100 & 0.5408 & 0.0135 & 0.32 & 5.67 & 7.36 & 0.0052 & 6.78 \\
1000 & 0.5129 & 0.0043 & 0.33 & 18.04 & 23.40 & 0.0017 & 21.56 \\
\bottomrule
\end{tabular}
\end{table}

\begin{corollary}[error of the expected cut]\label{cor:cut}
Let $F=\frac1{|E|}\sum_{e\in E}f_e$ be the expected cut fraction, and let $\widetilde F$ be the same average with the Markov or deletion rule applied to a set $R_e$ for each edge $e$. Then $|\widetilde F-F|\le\frac1{|E|}\sum_{e\in E}\min\{1,b_e\}$, where $b_e$ is the right-hand side of \eqref{eq:markov} or \eqref{eq:drop} for the edge $e$.
\end{corollary}
\begin{proof}
All values lie in $[0,1]$, so each edge contributes an error of at most $\min\{1,b_e\}$.
\end{proof}

An estimator that draws the edge, the shell bits and the bits of $R_e$ at random for each shot has expectation $\widetilde F$, because both rules average over classical bits. Its bias therefore obeys the same bound. This is a bound on the bias only. The statistical error of an estimate from finitely many shots comes on top of it.

\section{\texorpdfstring{Attained bounds for one node at $p=2$}{Attained bounds for one node at p = 2}}\label{sec:sharp}

\begin{proposition}\label{prop:sharp}
At $p=2$ with one truncated node, there are angles for which \eqref{eq:markov} is an equality with error $\frac{\sqrt5-1}4\approx0.309$, and angles for which \eqref{eq:drop} is an equality with error $\frac{\sqrt3}2\approx0.866$. Hence neither bound of Theorem~\ref{thm:bounds} remains true if its right-hand side is multiplied by a constant smaller than 1. Moreover, for $c_w=1$ there are nonzero angles with $\beta_1,\gamma_2\to0$ for which the ratio of the Markov error to the bound of Corollary~\ref{cor:mixer} tends to 1.
\end{proposition}
\begin{proof}
\emph{Markov rule.} Take the triangle on $u,v,w$ with $R=\{w\}$, so $d_w=c_w=2$ and $\ell_w=0$. Let $\tau=\frac{\sqrt5-1}2$, which satisfies $\tau^2=1-\tau$, and choose
\[
\gamma_1=\arccos(-\sqrt\tau),\qquad\gamma_2=\tfrac12\arccos(-\tau),\qquad\beta_1=\tfrac\pi2-\gamma_2,\qquad\beta_2=\tfrac\pi2+\gamma_2 .
\]
Expanding the eight amplitudes gives $f=\frac{3-\sqrt5}4$ and $\fM=\frac12$, so the error is $\frac{\sqrt5-1}4=\frac\tau2$. For the bound, $\gamma_2\approx0.356\,\pi$ gives $c_w\dist(\gamma_2,\pi\ZZ)>\frac\pi2$ and $\kappa_w=1$. Moreover $\sin2\beta_1=\sin2\gamma_2=\sqrt{1-\tau^2}=\sqrt\tau$ and $\sqrt{1-\cos^4\gamma_1}=\sqrt{1-\tau^2}=\sqrt\tau$. The bound is $\frac12\sqrt\tau\sqrt\tau=\frac\tau2$.

\emph{Deletion rule.} Take the 4-cycle with links $uv$, $uw$, $vw'$, $ww'$, and $R=\{w\}$, so $c_w=1$. Here $|\sin2\beta_2|=1$ below, so Corollary~\ref{cor:mixer} gives the same bound. For $\gamma_1=\frac\pi2$, $\beta_1=\frac\pi8$, $\beta_2=\frac\pi4$ and any $\gamma_2$, expanding the sixteen amplitudes gives
\[
f=\tfrac12(1-\sin2\gamma_2),\qquad\fD=\tfrac12(1-\sin\gamma_2).
\]
At $\gamma_2=\frac{2\pi}3$ the error is $\frac12\big|\sin\frac{4\pi}3-\sin\frac{2\pi}3\big|=\frac{\sqrt3}2$, and the bound is $\sin\frac\pi3=\frac{\sqrt3}2$.

\emph{Small angles.} Take the 4-cycle again, with $\gamma_1=\frac\pi2$ and $\beta_2=\frac\pi4$. Expanding the amplitudes gives, for all $\beta_1$ and $\gamma_2$,
\[
\fM-f=\tfrac18\sin4\beta_1\,\sin2\gamma_2=\tfrac12\sin2\beta_1\sin\gamma_2\cdot\cos2\beta_1\cos\gamma_2 .
\]
Here $c_w=1$, $d_w=2$ and $\ell_w=0$, so the bound with Corollary~\ref{cor:mixer} is $\frac12|\sin2\beta_1\sin\gamma_2|$, and the ratio is $|\cos2\beta_1\cos\gamma_2|$.
\end{proof}

The three expansions are elementary but long. We carried them out with computer algebra in exact arithmetic (functions \texttt{check\_sharp} and \texttt{check\_small\_sharp} of our code), and they are verified in Lean (Section~\ref{sec:lean}). The proposition shows that the bounds are sharp as uniform statements. It does not say that they are the best possible at given angles, and it says nothing about several truncated nodes. For several nodes the sum over $R$ adds worst cases that may not occur together. For $c_w=2$ and small $\gamma_2$ the Markov bound may be improvable: a numerical search on three small graphs found no ratio above 0.74 at $\gamma_2\le0.3$, and on the triangle the best ratio approaches about 0.71 for $\gamma_2\to0$.

Two simple changes of the examples keep the equality.
\begin{itemize}
\item \emph{Private neighbours.} Attach $\ell$ leaves to the node $w$ of the triangle and keep the angles. By step~4 of the proof of \eqref{eq:markov}, each leaf multiplies the error by $|\cos\gamma_1|$, and it does the same with the bound. The factor $|\cos\gamma_1|^{\ell_w}$ is therefore attained for every $\ell_w$.
\item \emph{Larger depth.} Insert layers with $\gamma=\beta=0$ between the two layers of the examples. They do not change the state, so the errors stay the same, and so do the bounds of Section~\ref{sec:general} for the truncated node, which is at distance 1. This gives equality for every $p$, but only in a trivial way.
\end{itemize}

\section{Nodes at any distance and weighted graphs}\label{sec:general}

We now truncate nodes at any distance $r$ with $1\le r\le p-1$, and we allow link weights: $\cut(x)$ is replaced by $\sum_{(a,b)\in E}J_{ab}[x_a\ne x_b]$ with real $J_{ab}$. Lemma~\ref{lem:support}, Theorem~\ref{thm:early}, Corollary~\ref{cor:shell} and Theorem~\ref{thm:split} remain true with $\gamma_k$ replaced by $J_{ab}\gamma_k$ on the link $(a,b)$, because their proofs only use that link phases are diagonal.

Let $w$ be at distance $r$ and put $m=p-r$. By Theorem~\ref{thm:early}, $w$ can be measured after mixer $m$. In the reduced circuit, the links of $w$ in cost layer $k$ lead to
\[
N_k(w)=\begin{cases}N(w),&k\le m,\\ N(w)\cap L_{r-1},&k=m+1,\\ \emptyset,&k>m+1.\end{cases}
\]
We consider two rules, which extend those of Section~\ref{sec:split}; the deletion rule there is the case $s_w=1$.
\begin{itemize}
\item \textbf{Markov rule:} measure $w$ also between cost layer $k$ and mixer $k$, for every $k=1,\dots,m$. Between two such measurements only one mixer and diagonal gates act on $w$. So $w$ is a classical Markov chain: a fair bit in the first cost layer that flips with probability $\sin^2\beta_k$ at mixer $k$.
\item \textbf{Deletion rule:} choose $s_w\in\{1,\dots,m+1\}$ and delete the links of $w$ from all cost layers after layer $s_w$. The node $w$ is not needed after cost layer $s_w$. For $s_w=1$ it is a fair random bit, and for $s_w=m+1$ nothing is lost.
\end{itemize}

\paragraph{Constants.} Write $S_k=|\sin2\beta_k|$, $C_k=|\cos2\beta_k|$, and
\[
\kappa_k=\sin\Big(\min\big\{\tfrac\pi2,\sum_{a\in N_k(w)}\dist(J_{wa}\gamma_k,\pi\ZZ)\big\}\Big),\qquad 2\le k\le m+1 .
\]
Put $\zeta_{m+1}=\omega_{m+1}=\omega_{m+2}=0$ and, for $k=m,\dots,1$,
\begin{equation}\label{eq:back}
\zeta_k=\min\big\{\tfrac12,\ \tfrac12\kappa_{k+1}+C_{k+1}\zeta_{k+1}+S_{k+1}\omega_{k+2}\big\},\qquad
\omega_k=\min\big\{\tfrac12,\ \omega_{k+1}+S_k\zeta_k\big\}.
\end{equation}
Let $\Pi_w$ be the set of private shell neighbours of $w$, which is empty unless $r=p-1$. Put
\[
\tau_1=\prod_{a\in\Pi_w}\abs{\cos(J_{wa}\gamma_1)}\;\Big(1-\prod_{a\in N(w)\setminus\Pi_w}\cos^2(J_{wa}\gamma_1)\Big)^{1/2}
\]
and $\tau_k=\min\{1,\,C_{k-1}\tau_{k-1}+\kappa_k\}$ for $2\le k\le m$. Table~\ref{tab:constants} explains these quantities. Finally let
\begin{equation}\label{eq:eps}
\varepsilon_w=\min\big\{\tfrac12,\ \omega_2+S_1\tau_1\zeta_1\big\}+\sum_{k=2}^{m}S_{k-1}\tau_{k-1}\omega_k .
\end{equation}

\begin{table}[t]
\centering
\caption{The quantities in Theorem~\ref{thm:chain} for a node $w$. The operators $A_k,B_k$ are from \eqref{eq:heis}; $(A_k)_Z$ is the part with $Z_w$, $\off(\cdot)$ the part with $X_w$ or $Y_w$, and $\sigma_{k,x}$ is the state of the other nodes when $w$ has the bit $x$ (Appendix~\ref{app:chain}).}
\label{tab:constants}
\small
\begin{tabular}{@{}lp{0.52\textwidth}l@{}}
\toprule
symbol & meaning & bounds \\
\midrule
$\kappa_k$ & how much cost layer $k$ lets the bit of $w$ act on its neighbours & change under the links of $w$ \\
$\zeta_k$ & how much the result still depends on the \emph{bit} of $w$ after mixer $k$ & $\norm{(A_k)_Z}$ \\
$\omega_k$ & how much the result depends on the \emph{coherence} of $w$ before mixer $k$ & $\norm{\off(B_k)}$ \\
$\tau_k$ & how well the other nodes can tell the two bits of $w$ apart after cost layer $k$ ($k\ge2$; for $k=1$ reduced by the private neighbours) & $\norm{\sigma_{k,0}-\sigma_{k,1}}_1$ \\
$S_k,\ C_k$ & share of coherence that mixer $k$ turns into a bit, and of a bit that it keeps & exact factors \\
\bottomrule
\end{tabular}
\end{table}

Each term of \eqref{eq:eps} has a simple reading. The sum runs over the measurements before mixers $k=2,\dots,m$. Mixer $k-1$ creates coherence of $w$ only in proportion to $S_{k-1}\tau_{k-1}$, and the result feels this coherence only in proportion to $\omega_k$. The first term is the measurement before mixer~1, where the coherence of the initial state $\ket+$ is still present.

\begin{theorem}[Markov rule at any distance]\label{thm:chain}
Let $p\ge2$, and let $R$ be any set of nodes at distances between $1$ and $p-1$. If the Markov rule is applied to every $w\in R$, the value of $f$ changes by at most $\sum_{w\in R}\varepsilon_w$.
\end{theorem}

\begin{theorem}[deletion rule at any distance]\label{thm:delete}
In the same setting, the deletion rule with cut-offs $s_w$ changes $f$ by at most
\[
\sum_{w\in R}\ \sum_{k=s_w+1}^{p-r_w+1}\sin\Big(\min\big\{\tfrac\pi2,\ \tfrac12\sum_{a\in N_k(w)}\dist(J_{wa}\gamma_k,2\pi\ZZ)\big\}\Big),
\]
where $r_w$ is the distance of $w$.
\end{theorem}

For $r=p-1$ and unit weights we have $m=1$, $\zeta_1=\frac12\kappa_2$ and $\omega_2=0$, so $\varepsilon_w=\frac12S_1\kappa_2\tau_1$ and Theorem~\ref{thm:chain} reduces to \eqref{eq:markov}. Theorem~\ref{thm:delete} with $s_w=1$ reduces to \eqref{eq:drop}. The first new case is $p=3$, $r=1$, where without the cut-offs at $\frac12$
\begin{equation}\label{eq:p3}
\varepsilon_w\le\tfrac12\Big[S_2\kappa_3\,(1+S_1\tau_1)+S_1\tau_1\,(\kappa_2+C_2\kappa_3)\Big].
\end{equation}
For small angles this bound is of second order, because of the term $S_2\kappa_3$, and no longer of third order as in Corollary~\ref{cor:small}. As before, this describes the bound and not the actual error.

\paragraph{A worked example.}
Take the infinite 3-regular tree at $p=3$ with its optimal angles, $\gamma\approx(0.422,0.798,0.937)$ and $\beta\approx(-0.609,-0.460,-0.236)$, and apply the Markov rule to one neighbour $w$ of the edge. So $r=1$, $m=2$, and $w$ is measured before mixer~1 and before mixer~2. The mixers give $S_1=0.938$, $S_2=0.795$ and $C_2=0.607$.

We first follow the observable backwards. In cost layer~3 only the link of $w$ to the edge counts, so $\kappa_3=\sin\gamma_3=0.806$. After mixer~2 the result depends on the bit of $w$ only through this link, which gives $\zeta_2=\frac12\kappa_3=0.403$. Mixer~2 turns coherence of $w$ into this bit in proportion to $S_2$, so $\omega_2=S_2\zeta_2=0.320$. In cost layer~2 all three links of $w$ count. Their angles add up to more than $\frac\pi2$, so $\kappa_2=1$ and $\zeta_1$ reaches its cap $\frac12$. Now we follow the state forwards. After cost layer~1 the three neighbours can tell the two bits of $w$ apart to the degree $\tau_1=(1-\cos^6\gamma_1)^{1/2}=0.651$. There are no private neighbours, because $w$ is not next to the shell. By \eqref{eq:eps},
\[
\varepsilon_w=\underbrace{\min\{\tfrac12,\ \omega_2+S_1\tau_1\zeta_1\}}_{\text{before mixer 1}}+\underbrace{S_1\tau_1\,\omega_2}_{\text{before mixer 2}}
=\min\{\tfrac12,\ 0.320+0.305\}+0.196=0.696 .
\]
The second term is a product of two effects: mixer~1 creates new coherence of $w$ ($S_1\tau_1$), and the result feels this coherence ($\omega_2$). The actual changes are 0.042 for the first measurement and 0.008 for the second. The first bound is at its cap $\frac12$, which holds for any circuit, so in this example the recursion gives no information about the first measurement. One source of this loss is $\kappa_2=1$: the bound allows the phases of all three links to act in the worst direction at once.

If $R$ contains all nodes at distances $1,\dots,p-1$, only $u$ and $v$ remain qubits under the Markov rule, and under the deletion rule with $s_w=1$ for every $w$. Both theorems then bound the error of a simulation with two qubits and classical random bits, for any depth and any degrees. The bound says something only when the sum is well below 1, which is often not the case (Section~\ref{sec:numerics}).

The proof of Theorem~\ref{thm:chain} is given in Appendix~\ref{app:chain}. It follows the proof of \eqref{eq:markov}, one measurement at a time. The new part is to track how the dependence on $w$ passes through several layers, backwards for the observable ($\zeta_k,\omega_k$) and forwards for the state ($\tau_k$).

\begin{proof}[Proof of Theorem~\ref{thm:delete}]
In the reduced circuit, delete the links of one node $w$ from one cost layer $k>s_w$ at a time. The deleted gate is $g=\prod_{a}e^{iJ_{wa}\gamma_k[x_a\ne x_w]}$, where $a$ runs over the nodes of $N_k(w)$ whose link to $w$ is still present. With each angle reduced to $[-\pi,\pi]$, its eigenvalues lie on an arc of half-angle at most $\frac12\sum_{a\in N_k(w)}\dist(J_{wa}\gamma_k,2\pi\ZZ)$. As in the proof of \eqref{eq:drop}, the value changes by at most $\norm{g^\dagger B_kg-B_k}$ with $0\le B_k\le1$, and Lemma~\ref{lem:arc} gives the corresponding term. Layers $k>p-r_w+1$ contain no link of $w$ in the reduced circuit. After all deletions only mixers act on $w$ after cost layer $s_w$, so $w$ is not needed any more. For $s_w=1$ it can be measured before the first cost layer by Lemma~\ref{lem:deferred}, where it is a fair random bit.
\end{proof}

\section{Numerical checks and usefulness}\label{sec:numerics}

The proofs do not depend on this section, and the numerical tests do not replace them. The checks of the theorems use a small state-vector simulator written for this purpose, on random connected graphs with at most 9 nodes, with and without triangles, and with angles drawn from $[-\pi,\pi]$, near multiples of $\frac\pi4$, or with small $\gamma_1,\gamma_2$.

\paragraph{Validity.}
Theorem~\ref{thm:early} with all measurements inserted at once (150 cases, $p=1,\dots,4$) and Theorem~\ref{thm:split} (150 cases, $p=2,3$) agree with the full circuit to $10^{-15}$. Theorem~\ref{thm:bounds} was tested on 10\,000 cases with one to three truncated nodes ($p=2,3,4$; private shell neighbours in 7659 of them), with and without Corollary~\ref{cor:mixer}. Theorems~\ref{thm:chain} and~\ref{thm:delete} were tested on 6000 cases, half of them weighted. For 2000 nodes at distance $p-1$ the formulas of Theorems~\ref{thm:chain} and~\ref{thm:delete} agree with those of Theorem~\ref{thm:bounds} up to rounding, and \eqref{eq:readout} held in 2000 random cases. In addition, a search maximised the ratio of error to bound over the angles for one truncated node on five small graphs (triangle, star, path, 4-cycle, triangle with a tail), with unit weights and with one set of random weights. It used the Nelder--Mead method over all $2p$ angles, with five random starts in $[-\pi,\pi]^{2p}$ for each graph, node, rule and choice of weights, at most 600 iterations per start, and no use of symmetries (116\,363 evaluations at $p=3$ and 154\,544 at $p=4$). Such a local search can miss maxima, so its ratios are numerical evidence and not a proof that a bound is sharp; equality is proved only for the examples of Section~\ref{sec:sharp}. No bound was violated. Without any cap on the bound, the search reached ratios between 0.965 and 1.000 for both rules and for distances 1 and 2. These ratios say little about the new terms of Theorem~\ref{thm:chain}. The largest Markov ratios occur where the sum in \eqref{eq:eps} vanishes, as in the trivial examples of Section~\ref{sec:sharp}. When we required this sum to supply at least a quarter of the bound, the largest ratio we found was about 0.7, at $p=3$ and at $p=4$.

\paragraph{What these tests cannot show.}
We compared the errors found in this search with deliberately weakened versions of \eqref{eq:eps} and \eqref{eq:back}. Removing the sum in \eqref{eq:eps} led to violations at $p=3$ and $4$, and removing the term $\kappa_k$ in $\tau_k$ at $p=4$ only. Halving the sum, or removing the term $S_{k+1}\omega_{k+2}$, led to none. For these two we also searched directly for angles that violate the weakened bound, and again found none. The numerical tests therefore do not confirm every constant in Theorem~\ref{thm:chain}; these constants rest on the proof and its formal verification, and some of them may not be optimal.

\begin{figure}[t]
\centering
\includegraphics[width=0.62\textwidth]{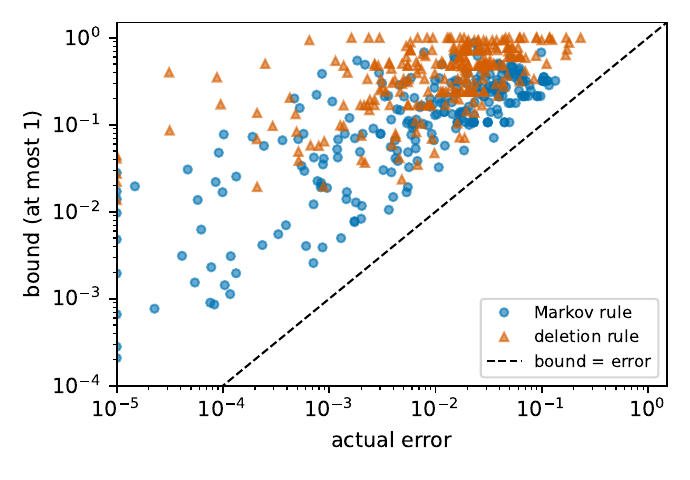}
\caption{Bound of Theorem~\ref{thm:bounds} with Corollary~\ref{cor:mixer} against the actual error at $p=2$, for all 45 edges of a Barab\'asi--Albert graph and a 3-regular graph with 14 nodes each. One to three randomly chosen neighbours are truncated. Two sets of angles are used per edge: the optimal angles of the regular tree with the matching degree, and random ones ($\gamma_k\in[0,1.2]$, $\beta_k\in[-0.8,0.8]$, uniform). This gives 266 cases per rule. The median ratio of bound to error is 11 for the Markov rule and 26 for the deletion rule. Bounds are cut off at 1, and errors below $10^{-5}$ are drawn at $10^{-5}$.}
\label{fig:bound}
\end{figure}

\paragraph{Size of the bounds.}
Figure~\ref{fig:bound} shows what to expect on less special graphs. The mean error is 0.024 for both rules, and the median ratio of bound to error is 11 for the Markov rule and 26 for the deletion rule. Without private neighbours and Corollary~\ref{cor:mixer} it would be 19 and 40. The deletion error is the smaller one in 67\% of the cases at tree angles and in 29\% at random angles. For nodes closer to the edge the bounds are weaker still. On the 3-regular tree at $p=3$ with optimal angles ($f=0.7924$), the Markov rule applied to a single node changes $f$ by 0.050 at distance 1 (the worked example of Section~\ref{sec:general}) and by 0.007 at distance 2, while the bounds are 0.70 and 0.11.

\paragraph{Depth 3.}
Table~\ref{tab:bench} compares errors and bounds at $p=3$ on small graphs of three families, for one truncated node at a time. The errors are moderate: the median is between 0.01 and 0.06 at distance 1, and between 0.001 and 0.011 at distance 2. The median bounds are 12 to 55 times larger for the Markov rule and 29 to 400 times larger for the deletion rule. Only at distance 2 in the Barab\'asi--Albert graphs does the Markov bound fall below 0.1, in 24\% of the cases. Truncating one node saves less than one qubit on average.

\begin{table}[t]
\centering
\caption{One truncated node at $p=3$, on all edges of two graphs with 14 nodes per family, at the optimal angles of the regular tree with the matching degree. Medians over all edges and nodes at the given distance $r$; the deletion rule keeps only cost layer~1; bounds are cut off at 1. The column ``saved'' is the mean number of qubits saved in the greedy schedule.}
\label{tab:bench}
\begin{tabular}{lrrrrrrr}
\toprule
 & & & \multicolumn{2}{c}{Markov rule} & \multicolumn{2}{c}{deletion rule} & \\
graphs & $r$ & cases & error & bound & error & bound & saved \\
\midrule
random 3-regular & 1 & 156 & 0.0565 & 0.70 & 0.0349 & 1.00 & 0.68 \\
 & 2 & 196 & 0.0112 & 0.22 & 0.0052 & 0.39 & 0.45 \\
Barab\'asi--Albert & 1 & 364 & 0.0129 & 0.50 & 0.0118 & 0.85 & 0.94 \\
 & 2 & 205 & 0.0027 & 0.15 & 0.0012 & 0.48 & 0.07 \\
Holme--Kim~\cite{holme2002}, clustered & 1 & 261 & 0.0209 & 0.65 & 0.0278 & 1.00 & 0.82 \\
 & 2 & 217 & 0.0035 & 0.18 & 0.0021 & 0.32 & 0.17 \\
\bottomrule
\end{tabular}
\end{table}

\paragraph{Do the bounds identify risky nodes?}
Only in part. On 20 Barab\'asi--Albert graphs with 11 nodes we compared all pairs of neighbours of the same edge at $p=2$. When the Markov bounds of the two nodes differ, the node with the larger bound has the larger error in 69\% of 3863 pairs; 756 pairs are tied. Guessing would give 50\%, and the bound without the factor for private neighbours already gives 67\%. For the deletion rule this holds in 98\% of 1410 pairs, but 3209 pairs are tied, since that bound only depends on the number of links to the edge. We also asked whether a predictor finds the \emph{safest} neighbour, on the 349 edges with at least three neighbours. Table~\ref{tab:ranking} shows that the Markov bound does better than guessing and than the degree, but no better than the norm alone. The factor for private neighbours thus makes the sums much smaller (Table~\ref{tab:tree}) but does not help to choose a node on these small graphs. A high degree is not a sign of safety here; on average nodes of high degree even have the larger errors.

\begin{table}[t]
\centering
\caption{Choosing the neighbour with the smallest Markov error at $p=2$, 349 edges. Share of edges on which the predictor finds it, mean error of the chosen node, and mean rank correlation (Kendall's $\tau$) between predictor and error. Ties are averaged.}
\label{tab:ranking}
\begin{tabular}{lrrr}
\toprule
predictor & found & error & Kendall's $\tau$ \\
\midrule
guessing & 20\% & & 0 \\
Markov bound (Corollary~\ref{cor:mixer}) & 27\% & 0.012 & 0.34 \\
norm only & 28\% & 0.013 & 0.38 \\
high degree is safe & 12\% & 0.022 & $-0.18$ \\
many private neighbours are safe & 22\% & 0.018 & $-0.02$ \\
\bottomrule
\end{tabular}
\end{table}

\paragraph{When does truncation pay?}
We looked at the two graphs with large registers and asked how many nodes must be truncated to fit every edge into a given number of qubits, and what error the Markov bound then certifies. Nodes were removed one at a time, always the one with the smallest bound.

At $p=2$ this is the co-authorship network. We used the optimal angles of the 7-regular tree, which matches the mean degree seen by an edge, and always took the node from the largest component. With 8 qubits, 557 of the 2742 edges are too large. The median number of truncated nodes is 4 and the median certified error is 0.56; it is below 0.1 on only 2\% of these edges. With 12 or 16 qubits, 193 edges are too large and no edge has a certified error below 0.5. This is close to a statement about a single clique of 20 authors, which contains 190 of these edges.

At $p=3$ it is the Barab\'asi--Albert graph with 1000 nodes. We took 40 random edges that need more than 24 qubits in the greedy schedule (median 39) and truncated nodes at distance 2, at the optimal angles of the 11-regular tree. On 16 of the edges this is not enough to reach 24 qubits. On the others the median number of truncated nodes is 22 and the median certified error is 0.72. It is below 0.1 on three of the 40 edges, with a smallest value of 0.03.

A better choice of nodes or a better schedule might improve these numbers somewhat. We conclude that our bounds certify a useful truncation only in rare cases. The actual errors may be much smaller, but the theorems do not show it.

\section{Formal verification}\label{sec:lean}

We verified all theorems, propositions and corollaries of this paper in the proof assistant Lean~4~\cite{moura2021} with its library Mathlib~\cite{mathlib2020}. The formal statements start from the circuit itself: density matrices on $\{0,1\}^V$ for a finite node set $V$, the gates of \eqref{eq:state} with real angles and, where the paper has them, link weights, measurements as dephasing maps, and the operator norm. Table~\ref{tab:lean} lists what is covered. The proofs contain no gaps and use only the three standard axioms of Lean's logic (propositional extensionality, choice, quotients).

\paragraph{How to repeat the check.}
We used Lean 4.37.0 and Mathlib v4.37.0 (commit \texttt{b19a33d}). The exact versions of all dependencies are fixed in the repository. In the folder \texttt{lean} of the release \texttt{v1.0}, the command \texttt{lake build} checks all files, after the prebuilt part of Mathlib has been downloaded as described in the README. It also prints the axioms on which each result depends. The expected output is in the file \texttt{axioms.txt}.

\paragraph{What the check means.}
Lean checks that the formal statements follow from the definitions. It cannot check that these statements say the same as this paper. That comparison has to be made by reading. The file \texttt{STATEMENTS.md} in the repository supports it: it lists the few definitions on which everything rests, and it assigns a formal statement to each statement of Table~\ref{tab:lean}, with the differences in form. The less visible links are formal statements too. The Markov rule is defined by the terms $y=y'$ of \eqref{eq:split}, but the bounds are proved for a circuit with a measurement; Lemma~\ref{lem:markov} connects the two. In the same way it is verified that a node whose links are deleted can be measured from the start, so that it is a random bit, and that a measured node enters the reduced circuit only as Theorem~\ref{thm:early} says.

\paragraph{Differences to the proofs in the text.}
The formal proof of Theorem~\ref{thm:chain} follows Appendix~\ref{app:chain}, with one simplification. It never uses trace norms or reduced states. Let $\varrho(\cdot)$ be the expectation value in the state after cost layer $k$. Instead of $\norm{\sigma_{k,0}-\sigma_{k,1}}_1\le\tau_k$ one proves the equivalent statement that $|\varrho(Q)|\le\tau_k\norm Q$ for every operator $Q$ that commutes with $Z_w$ and anticommutes with $X_w$. All steps then become algebra with $X_w$ and $Z_w$, and the average over the bits $t$ of other measured nodes, with Jensen's inequality, is not needed, because their measurements can be moved to the observable. The constants in \eqref{eq:change}--\eqref{eq:offB} are the same.

For Proposition~\ref{prop:register} the sequential schedule is an explicit list of gates. One theorem states that this list, run on the random bits of the shell, gives the cut probability $f$. Another one counts the open qubits while the list runs, where a node gets its qubit at its first gate and loses it when it is measured. The pathwidth is defined by path decompositions, and its equality with the vertex separation number~\cite{kinnersley1992} is proved as well, not assumed. For Proposition~\ref{prop:sharp} the amplitudes of the two small circuits are computed inside Lean; computer algebra only suggested the algebraic identities, which Lean checks.

\paragraph{What is not covered.}
Three things are outside the formal statements. Lemma~\ref{lem:arc} is verified for diagonal $g$ only, which is the only case we use. The remarks that a random choice of the classical bits gives an unbiased sample (after Corollaries~\ref{cor:shell} and~\ref{cor:cut}) are not formalised. And the numerical results, such as the tables and the greedy orders, are not part of the verification.

\begin{table}[t]
\centering
\caption{The formal verification: statements of the paper and their names in the files \texttt{QAOA.lean} (A), \texttt{QAOAMore.lean} (B), \texttt{QAOASharp.lean} (C) and \texttt{QAOACircuit.lean} (D). Theorems~\ref{thm:early}, \ref{thm:split}, \ref{thm:chain} and~\ref{thm:delete} are verified for all link weights.}
\label{tab:lean}
\small
\begin{tabular}{@{}l>{\raggedright\arraybackslash}p{0.60\textwidth}l@{}}
\toprule
statement & name & file \\
\midrule
Lemma~\ref{lem:support} & \texttt{support}, \texttt{reduced\_circuit}, \texttt{reduced\_mixer} & A, D \\
Lemma~\ref{lem:deferred} & \texttt{deferred} & D \\
Theorem~\ref{thm:early} & \texttt{early\_measurement}, \texttt{links\_after\_measurement} & A, D \\
Corollary~\ref{cor:shell} & \texttt{classical\_shell} & B \\
Proposition~\ref{prop:register} & \texttt{schedule\_correct}, \texttt{schedule\_width}, \texttt{register\_upper}, \texttt{register\_exact} & B \\
Equation~\eqref{eq:readout} & \texttt{readout\_bound} & B \\
Theorem~\ref{thm:split} & \texttt{exact\_decomposition} & B \\
Lemma~\ref{lem:markov} & \texttt{markov\_terms} & D \\
Theorem~\ref{thm:bounds}, \eqref{eq:markov} & \texttt{markov\_bound} & A \\
Theorem~\ref{thm:bounds}, \eqref{eq:drop} & \texttt{deletion\_bound}, \texttt{deletion\_bound'}, \texttt{deleted\_bits} & A, D \\
Lemma~\ref{lem:arc} & \texttt{arc\_lemma}; diagonal $g$ only & A \\
Corollary~\ref{cor:small} & \texttt{markov\_le\_deletion}, \texttt{markov\_small} & B \\
Corollary~\ref{cor:mixer} & \texttt{markov\_last\_mixer}, \texttt{deletion\_last\_mixer} & B \\
Corollary~\ref{cor:cut} & \texttt{cut\_fraction} & B \\
Proposition~\ref{prop:sharp} & \texttt{markov\_attained}, \texttt{deletion\_attained}, \texttt{no\_smaller\_constant}, \texttt{markov\_small\_attained}, \texttt{markov\_small\_sharp} & C \\
Theorem~\ref{thm:chain} & \texttt{markov\_rule} & A \\
Theorem~\ref{thm:delete} & \texttt{deletion\_rule}, \texttt{deleted\_bits} & A, D \\
Equations~\eqref{eq:change}--\eqref{eq:offB} & \texttt{one\_measurement}, \texttt{obs\_bounds}, \texttt{back\_cost}, \texttt{back\_mixer} & A \\
\bottomrule
\end{tabular}
\end{table}

\section{Scope and open questions}

The results hold for weighted and unweighted Max-Cut, for expectation values of single edges, and for noiseless circuits. Three limits deserve emphasis.
\begin{itemize}
\item \textbf{No quantum advantage is claimed.} The rules that remove qubits also help a classical simulator: at $p=2$ the sequential schedule can be sampled with a state vector of at most $3+\pw(G[N_1])$ qubits. For all our graphs this is at most 21 qubits, so no truncation was needed there. At $p=3$ this is no longer so for graphs with hubs. For light cones of small treewidth the edge values can be computed exactly without a quantum device~\cite{wangjh2025}.
\item \textbf{Worst-case statements.} The bounds add worst cases over nodes and layers and ignore cancellation. They hold at fixed angles and do not say how far truncation moves the optimal angles.
\item \textbf{Who can use this.} The exact rules help those who evaluate single edges, on a classical simulator or on a device with mid-circuit measurement. They do not help those who need a cut of the whole graph, and on noisy devices the many rounds of measurement and reset work against the saved qubits. Three quantities must be kept apart: the size of the register, which the exact rules reduce; the size of the light cone to be simulated, which truncation reduces at the price of an error; and the total cost of running the circuit, which may even grow.
\end{itemize}
We leave four questions open. Is there a bound for several truncated nodes that captures the cancellation between them? Which register size is optimal among all circuits, not only sequential schedules? Are the bounds of Section~\ref{sec:general} attained when several layers contribute? And how small can the register be at $p=3$ on graphs with hubs, where our schedule and our lower bound are far apart?

\section*{Data availability statement}
The code, its expected output and the Lean files are available at \url{https://github.com/ChuongQuoc1413017/qaoa-lightcone-truncation}; the release \texttt{v1.0} belongs to this version of the paper. The scripts \texttt{verify\_theorems.py} (tests of the theorems, the worked example of Section~\ref{sec:general} and both figures), \texttt{registers.py} (Tables~\ref{tab:register}, \ref{tab:p3} and~\ref{tab:tree} and the truncation test at $p=2$) and \texttt{usefulness.py} (Tables~\ref{tab:bench} and~\ref{tab:ranking}, the truncation test at $p=3$ and the readout test) produce the numbers of this paper, with fixed random seeds, Python 3.13 and the package versions given in the repository. The two real networks~\cite{watts1998,newman2006} are public; the repository says where to download them.

\section*{Acknowledgements}
\emph{AI disclosure.} The original idea of this work, including the two questions in the introduction, belongs to the author. Claude Opus 5.5 (developed by Anthropic) was used interactively to provide proof ideas and strategies, to write the Lean formalisation and compare its statements with the text, to sketch figures, and to improve the overall presentation and readability of the manuscript. Simulated referee reports by AI tools were used to find weak points of earlier versions. The theorems, propositions and corollaries were checked by the Lean kernel, which does not depend on the AI tool, within the limits stated in Section~\ref{sec:lean}; the numerical results were checked by the tests described in Section~\ref{sec:numerics}. The author reviewed these outputs and takes full responsibility for the content.

\appendix
\section{\texorpdfstring{Proof of Theorem~\ref{thm:chain}}{Proof of the Markov rule at any distance}}\label{app:chain}

\begin{proof}[Proof of Theorem~\ref{thm:chain}]
\emph{Step 1: one measurement at a time.} Insert the measurements node by node, and for each node in the order $k=1,\dots,m$. Consider the step that adds the measurement of $w$ before mixer $k$. Nodes treated earlier are measured at all their times, later ones are not, and $w$ is already measured before mixers $1,\dots,k-1$. Let $\rho_k$ be the state right after cost layer $k$, and let $B_k$ and $A_k$ be the observables right before and right after mixer $k$, as in \eqref{eq:heis}. The measurements $\Delta_{w'}$ of other nodes $w'$ are now part of the circuit. They do not enlarge supports, do not increase operator or trace norms, preserve $0\le\,\cdot\,\le1$, act trivially on $w$ and commute with conjugation by diagonal unitaries. So they affect none of the estimates below, and we do not mention them again.

For an operator $A$ write $A=1\otimes A_I+X_w\otimes A_X+Y_w\otimes A_Y+Z_w\otimes A_Z$ and $\off(A)=\frac12(A-Z_wAZ_w)=X_w\otimes A_X+Y_w\otimes A_Y$. The change in this step is
\begin{equation}\label{eq:change}
\Tr[B_k(\rho_k-\Delta_w\rho_k)]=\Tr[\off(B_k)\,\rho_k]=\Tr[\off(B_k)\off(\rho_k)].
\end{equation}

\emph{Step 2: the observable.} We show for $k=m,\dots,1$ that
\begin{equation}\label{eq:obs}
\norm{(A_k)_Z}\le\zeta_k,\qquad\norm{\off(A_k)}\le\omega_{k+1},\qquad\norm{\off(B_k)}\le\omega_k .
\end{equation}
The bounds by $\frac12$ hold because $0\le A_k,B_k\le1$: the $Z$ part is half the difference of the two diagonal blocks, and $\off(B_k)=\off(B_k-\frac12)$ with $\norm{B_k-\frac12}\le\frac12$.

By Lemma~\ref{lem:support}, $B_{m+1}$ acts on $L_{r-1}$, so $\off(B_{m+1})=0$ and $(B_{m+1})_Z=0$. Since $D_{k+1}$ is diagonal, $\off(A_k)=D_{k+1}^\dagger\off(B_{k+1})D_{k+1}$, which gives the second bound in \eqref{eq:obs} from the third one for $k+1$. Next, let $b_0,b_1$ be the diagonal blocks of $B_{k+1}$ and let $D(x)$ be $D_{k+1}$ with $x_w=x$. Then
\[
(A_k)_Z=\tfrac12\big(D(0)^\dagger b_0D(0)-D(1)^\dagger b_1D(1)\big)=\tfrac12D(1)^\dagger\big[(g^\dagger b_0g-b_0)+(b_0-b_1)\big]D(1),
\]
with $g=D(0)D(1)^\dagger=\prod_{a\in N_{k+1}(w)}e^{-iJ_{wa}\gamma_{k+1}Z_a}$. Shifting one of the angles $J_{wa}\gamma_{k+1}$ by $\pi$ changes $g$ only by a sign. The eigenvalues of $g$ thus lie, up to a phase, on an arc of half-angle $\sum_a\dist(J_{wa}\gamma_{k+1},\pi\ZZ)$, and Lemma~\ref{lem:arc} gives
\begin{equation}\label{eq:zrec}
\norm{(A_k)_Z}\le\tfrac12\kappa_{k+1}+\norm{(B_{k+1})_Z}.
\end{equation}

Now consider mixer $k$, with $M_k'$ its part on the other nodes. Conjugation by $e^{i\beta X}$ leaves $X$ unchanged and maps $Y\mapsto\cos2\beta\,Y-\sin2\beta\,Z$ and $Z\mapsto\cos2\beta\,Z+\sin2\beta\,Y$. Hence, writing $\simeq$ for equality up to conjugation by $M_k'$,
\begin{align}
\off(B_k)&\simeq \big(X_w\otimes(A_k)_X+\cos2\beta_k\,Y_w\otimes(A_k)_Y\big)+\sin2\beta_k\,Y_w\otimes(A_k)_Z,\label{eq:offB}\\
(B_k)_Z&\simeq \cos2\beta_k\,(A_k)_Z-\sin2\beta_k\,(A_k)_Y.\notag
\end{align}
Conjugation by $X_w$ changes the sign of the $Y$ part of $\off(A_k)$ and keeps the $X$ part. The first bracket in \eqref{eq:offB} is therefore a convex combination of $\off(A_k)$ and $X_w\off(A_k)X_w$, and its norm is at most $\norm{\off(A_k)}\le\omega_{k+1}$. In the same way $\norm{(A_k)_Y}\le\omega_{k+1}$. So $\norm{\off(B_k)}\le\omega_{k+1}+S_k\zeta_k$ and $\norm{(B_k)_Z}\le C_k\zeta_k+S_k\omega_{k+1}$. Together with \eqref{eq:zrec} these are the recursions \eqref{eq:back}, and \eqref{eq:obs} follows by induction.

\emph{Step 3: the state.} After $w$ has been measured before mixer $k$, the state is $\sum_x\ket x\!\bra x_w\otimes\sigma_{k,x}$. By the symmetry of the fair coin and of the mixer, $\Tr\sigma_{k,x}=\frac12$. This step is needed only for $m\ge2$. Then $r\le p-2$, so $w$ has no shell neighbours and $\Pi_w=\emptyset$. We show that $\norm{\sigma_{k,0}-\sigma_{k,1}}_1\le\tau_k$ for $1\le k\le m$. For $k=1$, with the notation of the proof of \eqref{eq:markov}, $\sigma_{1,x}=\frac12\EE_t\ket{\Phi_x^t}\!\bra{\Phi_x^t}$. The difference of two pure states with overlap $z$ has trace norm $2\sqrt{1-|z|^2}$, so by Jensen's inequality the difference is at most $\EE_t\sqrt{1-|z_t|^2}\le\sqrt{1-|\EE_tz_t|^2}=\tau_1$, since $\EE_tz_t=\prod_{a}\cos(J_{wa}\gamma_1)$. For $k\ge2$, mixer $k-1$ mixes the two blocks with probabilities $\cos^2\beta_{k-1}$ and $\sin^2\beta_{k-1}$, which multiplies their difference by $\cos2\beta_{k-1}$. Cost layer $k$ then conjugates the two blocks by unitaries that differ by a factor $g$ as in step~2. For $\sigma\ge0$ with $\Tr\sigma=\frac12$ and every $\zeta\in\CC$,
\[
\norm{g\sigma g^\dagger-\sigma}_1=\norm{(g-\zeta)\sigma-\sigma(g-\zeta)}_1\le2\norm\sigma_1\norm{g-\zeta}=\norm{g-\zeta},
\]
and the choice of $\zeta$ in Lemma~\ref{lem:arc} gives $\kappa_k$. Hence the difference grows to at most $C_{k-1}\tau_{k-1}+\kappa_k$. It never exceeds 1.

\emph{Step 4: the change for $k\ge2$.} Applying mixer $k-1$ to $\sum_x\ket x\!\bra x_w\otimes\sigma_{k-1,x}$ creates the off-diagonal part $\pm\frac12\sin2\beta_{k-1}\,Y_w\otimes(\sigma_{k-1,0}-\sigma_{k-1,1})$, up to unitaries on the other nodes. Its trace norm is at most $S_{k-1}\tau_{k-1}$, and the diagonal cost layer $k$ does not change this norm. By \eqref{eq:change} and \eqref{eq:obs}, the change is at most $S_{k-1}\tau_{k-1}\,\omega_k$.

\emph{Step 5: the change for $k=1$.} By \eqref{eq:change}, and since $\norm{\off(\rho_1)}_1\le1$, the change is at most $\norm{\off(B_1)}\le\frac12$. Alternatively, we use the two parts of \eqref{eq:offB}. The first contributes at most $\omega_2$. The second is $\sin2\beta_1\Tr[(Y_w\otimes M_1'^\dagger(A_1)_ZM_1')\rho_1]$. Steps 3 and 4 of the proof of \eqref{eq:markov}, with the factors $\cos(J_{wa}\gamma_1)$ in place of $\cos\gamma_1$, bound it by $S_1\zeta_1\tau_1$. The factors for $a\in\Pi_w$ are allowed because $(A_1)_Z$ acts as the identity on the shell. So the change is at most $\min\{\frac12,\omega_2+S_1\tau_1\zeta_1\}$.

Adding the changes of steps 4 and 5 for $k=1,\dots,m$ gives $\varepsilon_w$, and adding over $w\in R$ proves the theorem. After mixer $m$ the node can be measured without error by Theorem~\ref{thm:early}.
\end{proof}

\bibliographystyle{unsrt}
\bibliography{references}

\end{document}